\documentclass[11pt]{article}

\usepackage[letterpaper,margin=1in]{geometry}
\usepackage[T1]{fontenc}
\usepackage[utf8]{inputenc}
\usepackage[english]{babel}
\usepackage{lmodern}
\usepackage{microtype}

\usepackage{amsmath,amssymb,amsthm}
\usepackage{mathtools}
\usepackage{thmtools}
\usepackage{thm-restate}
\usepackage{graphicx}
\usepackage{xcolor}
\usepackage[noadjust]{cite}
\usepackage{hyperref}
\hypersetup{
    colorlinks=true,
    allcolors=blue!60!black,
    pdftitle={Stochastic online sorting on larger arrays},
    pdfauthor={Antoni Buraczewski, Paweł Gawrychowski},
}
\usepackage[capitalize,nameinlink]{cleveref}

\numberwithin{equation}{section}
\numberwithin{figure}{section}

\newtheorem{theorem}{Theorem}[section]
\newtheorem{lemma}[theorem]{Lemma}
\newtheorem{corollary}[theorem]{Corollary}
\newtheorem{proposition}[theorem]{Proposition}

\newcommand{\E}[1]{{\mathbb E \left[ #1 \right]}}
\newcommand{\Prob}[1]{{\mathbb P \left[ #1 \right]}}
\newcommand{\Z}{{\mathbb Z}}

\newcommand{\R}{{\mathbb R}}
\newcommand{\A}{{\mathcal A}}
\newcommand{\T}{{\mathcal T}}
\newcommand{\I}{{\mathcal I}}

\newcommand{\Oh}{\mathcal{O}}

\newcommand{\eps}{{\varepsilon}}
\renewcommand{\epsilon}{{\varepsilon}}

\DeclarePairedDelimiter\ceil{\lceil}{\rceil}

\DeclarePairedDelimiter\abs{|}{|} 
\DeclarePairedDelimiter\pa{(}{)} 
\DeclarePairedDelimiter\spa{[}{]} 
 
\DeclareMathOperator{\polylog}{polylog}
\DeclareMathOperator{\poly}{poly}

\begin{document}

\title{Stochastic online sorting on larger arrays\thanks{Partially supported by the Polish National Science Centre grant number 2023/51/B/ST6/01505.}}
\author{Antoni Buraczewski\thanks{Institute of Computer Science, University of Wrocław, Poland.}
\and Paweł Gawrychowski\footnotemark[2]}
\date{}

\maketitle

\begin{abstract}
In the online sorting problem, we have an initially empty array consisting of $(1+\epsilon)n$ cells, and receive elements $a_{1}, a_{2}, \ldots, a_{n} \in [0,1]$.
Each element has to be irrevocably placed into an empty cell before receiving the next element, with the goal being
to minimise the sum of differences of elements occupying consecutive nonempty cells. In the stochastic version, each $a_{i}$ is chosen uniformly
and independently at random.

For $\epsilon=0$, Hermansen [ESA 2026] showed an algorithm with expected cost of $\Oh(\log n)$, and
Hu [SODA 2026] established a lower bound of $\Omega(\log n)$.
Hermansen's algorithm generalises to $\epsilon>0$ with expected cost of $\Oh(1+\log{\frac{1}{\epsilon}})$,
but no lower bound is known for the general case.
Further, if we are interested in a non-trivial guarantee on the cost that holds with high probability,
such an algorithm is only known for $\epsilon=0$.

We bridge this gap by providing a conceptually simple black-box reduction from $\epsilon > 0$ to $\epsilon = 0$: denoting by $\T(n)$
an upper bound on the cost of an algorithm for an array of size $n$ that holds with high probability,
we obtain an algorithm for the general case achieving cost $\Oh\pa{1+\T\pa{\frac{1}{\epsilon^{22}}}}$ with high probability.
In particular, by plugging in the algorithm for $\epsilon=0$ given by Kalavas, Platanos, and Tolias [STACS 2026],
this allows us to automatically obtain an algorithm for the general case achieving cost $\Oh(1+\log^{2}\frac{1}{\epsilon})$ with high probability.
On the lower bound side, we show how to streamline and generalise Hu's approach 
to show a lower bound of $\Omega\pa{1+\log{\frac{1}{\epsilon}}}$.
\end{abstract}

\section{Introduction}

Aamand, Abrahamsen, Beretta, and Kleist~\cite{DBLP:conf/soda/AamandA0K23} introduced the following natural combinatorial problem as a useful
tool for studying several online geometric packing problems. We have an initially empty array consisting of $(1+\epsilon)n$ cells, for some $\epsilon \geq 0 $.
We receive an online stream $a_{1}, a_{2}, \ldots, a_{n}$ of elements from $[0,1]$. After receiving $a_{i}$ (but before seeing $a_{i+1}$), we need to 
irrevocably place $a_{i}$ into an empty cell. Finally, after having seen all $n$ elements, our choice is evaluated by computing the sum
of differences of elements in consecutive nonempty cells. More formally, if we list the elements in the array in the natural left-to-right order to
obtain $b_{1},b_{2},\ldots,b_{n}$, then the cost is defined as:
\[\sum_{i=1}^{n-1}\abs{b_{i+1}-b_i}.\]
We call this problem online sorting.
Of course, if the entire stream was known, the best choice would be to take $b$ as the sorted version of $a$, obtaining cost $\max_{i} a_i -\min_{i} a_i \leq 1$.
However, this is an online problem, and we are not given the entire stream in advance.

For $\epsilon = 0$, Aamand, Abrahamsen, Beretta, and Kleist~\cite{DBLP:conf/soda/AamandA0K23} showed that $\Theta(\sqrt{n})$ is the right answer:
there exists an algorithm that achieves such cost for any stream, and there is a matching lower bound for any deterministic algorithm. Later,
Abrahamsen, Bercea, Beretta, Klausen, and Kozma~\cite{DBLP:conf/esa/AbrahamsenB0K024} extended the lower bound to randomised algorithms.
It is thus natural to consider larger values of $\epsilon > 0$, hopefully overcoming the strong lower bound of $\Omega(\sqrt{n})$.
For online sorting, the initial paper established a lower bound of $\Omega(1/(1+\epsilon) \cdot \log n/\log\log n)$, and an algorithm
with cost of $2^{\Oh(\sqrt{\log n} \sqrt{\log\log n+\log(1/\epsilon)})}$.
This exponential gap was very soon narrowed by improving the upper bound to $(\log n/\epsilon)^{\Oh(\log\log n)}$~\cite{DBLP:conf/waoa/NirjhorW25} and
then $\Oh(\log^{2}n/\epsilon)$~\cite{DBLP:conf/soda/AzarPV26}.

\paragraph{Related work.}
In the related (but not directly connected) online list labeling problem we also have an initially empty array consisting of $(1+\epsilon)n$ cells, for some $\epsilon > 0$,
and receive an online stream of elements. However, now we are required to keep the elements
in sorted order (possibly with gaps), but at the same time are allowed to move them arbitrarily after each insertion. The goal in
the list labeling problem is to minimise the \emph{recourse}, defined as the number of moved items.
For $\epsilon=\Theta(1)$, after a long line of results starting in the 80s~\cite{DBLP:conf/icalp/ItaiKR81}, it has been recently shown that recourse
$\Oh(\log^{3/2}n)$ is possible~\cite{DBLP:journals/siamcomp/BenderCFKKW25}, and (even more recently) this has been improved to~$\Oh(\log n \cdot (\log\log n)^{3})$~\cite{DBLP:conf/focs/Bender0FK0KS24}, almost matching the lower bound of $\Omega(\log n)$~\cite{DBLP:conf/icalp/BulanekKS13}.

\paragraph{Stochastic online sorting.} 
Abrahamsen, Bercea, Beretta, Klausen, and Kozma~\cite{DBLP:conf/esa/AbrahamsenB0K024} introduced another approach for overcoming the strong
lower bound existing for $\epsilon = 0$. Namely, they suggested assuming that the stream consists of elements chosen uniformly and independently at random.
We call this variant stochastic online sorting.
Under such an assumption, they designed an algorithm with cost $\Oh((n\log n)^{1/4})$ holding with probability at least $1-2/n$.
The design of this algorithm uses some insights from the area of hashing.

For the variant with $\epsilon > 0$, which we call stochastic online sorting on larger arrays, the authors of \cite{DBLP:conf/esa/AbrahamsenB0K024} 
further exploited the connection to hash tables,
and used Knuth's analysis of linear probing to design an algorithm with expected cost $\Oh(1+1/\epsilon)$.
Soon afterwards, Hu~\cite{DBLP:conf/soda/000126b} almost resolved the complexity of stochastic online sorting by showing a
lower bound of $\Omega(\log n)$ (for both deterministic and randomised algorithms) and an algorithm with expected cost $\log n \cdot 2^{\Oh(\log^{*}n)}$.
We stress that here the expectation is only with respect to the randomness present in the input.
Further, Hu also designed another algorithm achieving cost $\polylog n$ with high probability. In parallel work,
Kalavas, Platanos, and Tolias~\cite{DBLP:conf/stacs/KalavasPT26} obtained an algorithm achieving cost $\Oh(\log^{2}n)$ with high probability.
Very recently, Hermansen~\cite{DBLP:conf/esa/Hermansen26} designed an algorithm with expected cost 
$\Oh(\log n)$ for $\epsilon=0$, thus matching the lower bound, and $\Oh(1+\log\frac{1}{\epsilon})$ for the general case.
Thus, the complexity of stochastic online sorting is reasonably well understood.
However, for stochastic online sorting on larger arrays,
no algorithm with a non-trivial upper bound on the cost that holds with high probability is known,
and it is not clear if $\Oh(1+\log\frac{1}{\epsilon})$ is the right answer for the expected cost.

\paragraph{Our contribution.} 
We provide a conceptually simple black-box reduction of the general case to that of $\epsilon = 0$. More formally, we show the following.

\begin{restatable}{theorem}{main}
\label{thm:main}
    Assume that $\epsilon \leq 1/2$ and there exists an algorithm for \emph{stochastic online sorting} achieving cost $\T(n)$
    with high probability\footnote{We assume that $\T(\cdot)$ is monotone and that for fixed $C > 0$, $\T\pa{Cn} = \Oh\pa{\T\pa{n}}$.}. Then there exists an algorithm for \emph{stochastic online sorting on larger arrays} achieving cost
    $\Oh\pa{\T\pa{\epsilon^{-22}}}$ with high probability.
\end{restatable}

\noindent By plugging in the best known algorithm for $\epsilon =0 $ that works with high probability~\cite{DBLP:conf/stacs/KalavasPT26}
(and observing that for $\epsilon > 1/2$ we can use the algorithm for $\epsilon = 1/2$ without using the additional available space)
this allows us to obtain the following.

\begin{corollary}
There exists an algorithm for \emph{stochastic online sorting on larger arrays} achieving cost $\Oh(1+\log^{2}\frac{1}{\epsilon})$ with high probability.
\end{corollary}

Next, we show how to streamline and extend Hu's lower bound to the general case, obtaining 
a lower bound that matches Hermansen's upper bound~\cite{DBLP:conf/esa/Hermansen26}.

\begin{restatable}{theorem}{mainlower}
\label{thm:main2}
    Any algorithm for \emph{stochastic online sorting on larger arrays} has expected cost at least $\Omega\pa{1+\log{\frac{1}{\epsilon}}}$, for $n \geq \frac1\eps$.
\end{restatable}

\paragraph{Overview of the previous algorithm.}
The algorithm of Abrahamsen, Bercea, Beretta, Klausen, and Kozma~\cite{DBLP:conf/esa/AbrahamsenB0K024} leverages a connection of
stochastic online sorting to linear probing.
Intuitively, the number $a_i$ should be inserted somewhere near the $\pa{a_i \cdot (1+\epsilon)n}$-th place in the array.
However, this exact place may already be occupied, and we have to resolve conflicts that arise in this way. This is rather similar
to what happens when we want to implement a hash table, and need to resolve collisions. Probably the simplest solution is to use linear probing:
find the first empty cell after the cell into which we want to insert the element.
To apply such an approach to stochastic online sorting, the authors of \cite{DBLP:conf/esa/AbrahamsenB0K024} observe that
the difference between two elements in consecutive nonempty cells is bounded by the times of inserting them into the hash table.
This allowed them to upper bound the expected cost by $\Oh\pa{\frac1{\epsilon}}$.
The average time of insertion of an element into a hash table grows with the \emph{load factor} of the table.
This suggests that, to obtain a better algorithm, one might try to use linear probing on a hash table with a smaller load factor.

\paragraph{Our algorithm.} 
We combine the above idea with another classical tool: balls into bins. In this well-studied problem,
we are given $n$ balls and $m$ bins with capacity $r$. Each ball is independently inserted into a uniformly random bin.
Some of the bins may exceed their capacities, and we want
to analyse the distribution of the number of overflowed bins or overflowing balls.

In our algorithm, the array is divided into a main part and a backyard. The main part is divided into $m$ blocks of size slightly more than $r$ responsible for collecting the elements from specific intervals. This way, each element from $[0, 1]$ is assigned to a block. Each block is an array for a different instance of stochastic online sorting arranging the elements inside it. The elements overflowing the assigned blocks are sent to the backyard. The backyard is also divided into blocks of cells. Each such backyard block is a slot for a hash table. When a main block overflows, it occupies a free backyard block collecting the excess elements from the main block. The blocks are maintained with linear probing. If necessary, subsequent blocks are allocated. In each backyard block, similarly to the main blocks, an instance of stochastic online sorting arranges the incoming elements. Thanks to the blocks in the main part, the load of the hash table is much smaller than if we directly inserted the elements into the hash table.
However, we lose the uniform distribution on the blocks and we have to use a custom analysis of linear probing, causing an additional technical difficulty.

\paragraph{The model.}
In the upper bound, we first analyse the expected cost, and then obtain an upper bound on the cost that holds with high probability.
In the lower bound, we analyse the expected cost.
The expectation in the upper bound is only due to the randomness
in the input (and, possibly, in the algorithm used as a black-box solution for $\epsilon=0$). For the lower bound, we allow the algorithm itself to be randomised.
Since there are two parameters, $\epsilon$ and $n$, talking about asymptotic bounds is somewhat tricky. 
Thus, formally speaking, we assume that $\epsilon$ is a function of $n$. 
However, to avoid clutter, we simply write $\epsilon$ instead of $\epsilon(n)$.
The reader should keep in mind that the constant hidden in $\Oh$ is independent
of both $\epsilon$ and $n$.
When talking about the cost upper bounded by $C$ with high probability, we mean the following:
for every $c > 0$, the algorithm has cost $\Oh\pa{C}$ with probability at least $1-n^{-c}$,
where the constant hidden in $\Oh$ may depend on $c$.

\section{Preliminaries}

\begin{proposition}
    If $\epsilon = 0$ and the elements in the sequence were sampled from the interval $[\alpha, \beta]$ instead of $[0, 1]$ then there is an algorithm for \emph{stochastic online sorting} with expected cost $\pa{\beta-\alpha}\cdot\T(n)$.
    \label{lem:linear}
\end{proposition}
\begin{proof}
    We initialise the procedure for \emph{stochastic online sorting}. Each time we receive a number $a_i$, we give $a_i' = \frac{a_i-\alpha}{\beta-\alpha}$ to the procedure and let it decide which place in the array it should occupy. Since the function mapping $a_i \mapsto a_i'$ is linear, it follows that $a_i'$ is uniformly distributed on $[0, 1]$. The bound on cost follows by observing that $\abs{a_i-a_j} = \pa{\beta-\alpha}\abs{a_i'-a_j'}$.
\end{proof}

We call this procedure $\texttt{Stochastic-Online-Sorting}(\alpha, \beta)$ and refer to $[\alpha, \beta]$ as its interval.

\begin{proposition}
    The cost after inserting only a prefix of the sequence $a$ is non-decreasing in the length of the prefix.
\end{proposition}
\begin{proof}
    If the number $a_i$ is inserted into the array between $x$ and $y$, the cost increases by $\abs{x-a_i} + \abs{a_i-y} - \abs{x-y}$, which is nonnegative by the triangle inequality. If it is inserted between $x$ and the boundary of the array, the cost increases by $\abs{x-a_i}$.
\end{proof}

\begin{corollary}
    If an instance of \textnormal{\texttt{Stochastic-Online-Sorting}} receives a sequence of length less than the size of its array, the expected cost is still bounded by $\T(n)$.
    \label{lem:shorter_sequence}
\end{corollary}

\begin{lemma}[Chernoff's bound]
    Given $n$ independent $0$-$1$ random variables $\pa{X_i}_{i=1}^n$ with $\E{X_i} = p$, let $X = X_1 + \dots + X_n$. Then for any $\theta > 0$
    \[\Prob{X \geq pn(1+\theta)} \leq \exp\pa*{-\frac{\theta^2np}{2+\theta}}.\]
\end{lemma}

\begin{lemma}[Hoeffding's inequality]
    Given $n$ independent random variables $\pa{X_i}_{i=1}^n$ such that $X_i \in \spa{a, b}$, let $X = X_1 + \dots + X_n$. Then for any $t > 0$
    \[\Prob{X \geq t + \E{X}} \leq \exp\pa*{-\frac{2t^2}{n(b-a)^2}}.\]
\end{lemma}

\section{The reduction}

We assume that $\epsilon \leq 1/2$ and define $\delta = \epsilon/3$, $r = \delta^{-3}$, $m = \frac nr$ (for the purpose of presentation, we assume that $\delta^{-1}, m$ are integers). Divide the array of size $(1+\eps)n = (1+3\delta)n$ into $m$ blocks $A_1, \dots, A_m$ of size $r(1+\delta)$ each and $2m$ blocks $B_1, \dots,B_{2m}$ of size $r\delta$ each, in this order.

Each block $A_i$ and $B_i$ is an array for a separate black-box instance of \texttt{Stochastic-\allowbreak Online-\allowbreak Sorting}.
Each instance will accept elements from its own interval (instead of $[0,1]$).
The interval for the instance running on block $A_i$ is $\spa*{\frac{i-1}m, \frac im}$. The intervals of instances for blocks $B_i$ are also of the form $\spa*{\frac{j-1}m, \frac jm}$, but for some integer $j$ which is determined during the execution of the algorithm. Namely, if $x$ is the first value inserted into block $B_i$, we set $j(i)$ such that $x \in \spa*{\frac{j-1}m, \frac jm}$.

Since each block is an array for \texttt{Stochastic-Online-Sorting}, we can just specify for each element of $a$ to which block we insert it and let the corresponding black-box instance decide which place this element should occupy. We only have to make sure that the elements inserted into each block come from the uniform distribution on the respective interval. Given a number $a_i$ we calculate the integer $1\leq j \leq m$ such that $a_i \in \spa*{\frac{j-1}m, \frac jm}$. Then we decide into which block we should insert $a_i$:
\begin{enumerate}
    \item If block $A_j$ is not full, we insert $a_i$ into this block.
    \item If block $A_j$ is full and $a_i$ is the first element overflowing $A_j$, we choose the minimum $j' \geq j$ such that block $B_{j'}$ is empty. Then we insert $a_i$ into $B_{j'}$. Recall that prior to inserting, we have to initialise $\texttt{Stochastic-Online-Sorting}\pa*{\frac{j-1}m, \frac jm}$ on $B_{j'}$. If there is no such $j'$, we return FAIL.
    \item If block $A_j$ is full and $a_i$ is not the first element overflowing $A_j$, let $B_{j^*}$ be the block where the previous element overflowing $A_j$ was inserted.
    \begin{enumerate}
        \item If $B_{j^*}$ is not full, we insert $a_i$ into $B_{j^*}$.
        \item If $B_{j^*}$ is full, we find the index $j'\geq j$ of the next empty block. Then we insert $a_i$ into $B_{j'}$ (after initialising $\texttt{Stochastic-Online-Sorting}\pa*{\frac{j-1}m, \frac jm}$ on $B_{j'}$). If such a $j'$ does not exist, we return FAIL.
    \end{enumerate}
\end{enumerate}
If the algorithm returns FAIL, the remaining elements are inserted arbitrarily.

\begin{figure}[h]
\centering
\includegraphics[width=\textwidth]{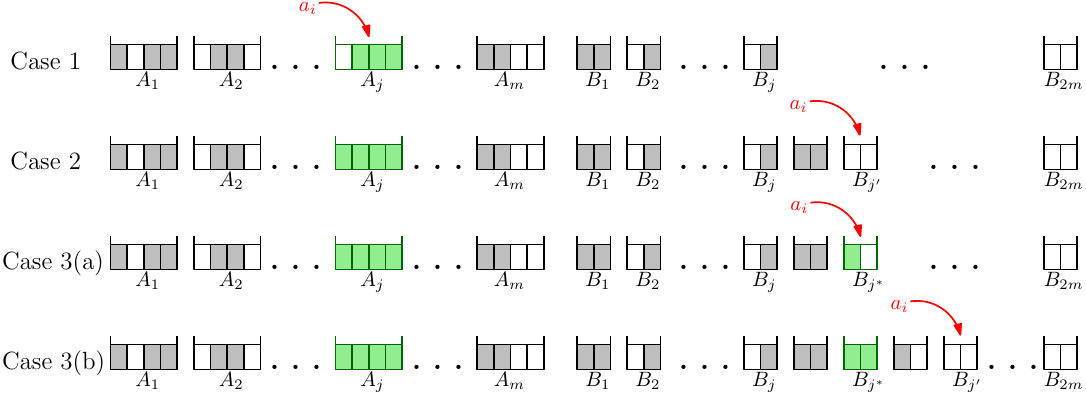}
\caption{Illustration of the algorithm. Blocks containing elements from range $\spa*{\frac{j-1}m, \frac jm}$ are green.}
\end{figure}

\subsection{Correctness}

For correctness we have to prove that each instance of $\textnormal{\texttt{Stochastic-Online-Sorting}}\pa*{\frac{i-1}m, \frac im}$ receives a sequence with elements chosen independently and uniformly from $\spa*{\frac{i-1}m, \frac im}$.

This condition can be checked easily for each block $A_i$. The sequence of numbers inserted into this block is a subsequence of the entire sequence $a$ consisting of elements from the interval $\spa*{\frac{i-1}m, \frac im}$. Since the distribution of $a$ is uniform on $[0, 1]$, the distribution of the restricted subsequence is uniform on $\spa*{\frac{i-1}m, \frac im}$. The condition for blocks $B_j$ can be argued similarly: the algorithm guarantees that the elements inserted into $B_j$ form a contiguous subsequence of those overflowing $A_i$ for some $i$. Thus, we also have uniform distribution on $\spa*{\frac{i-1}m, \frac im}$ (where $i$ is determined by the first element entering $B_j$).

Normally, in an instance of \texttt{Stochastic-Online-Sorting} the size of the array is equal to the number of inserted elements. Here, we explicitly check if each block is not full but it may happen that the block is larger than the number of inserted elements. However, by~\Cref{lem:shorter_sequence} this is not a problem.

\subsection{Complexity}
\label{sec:main}

We analyse the complexity of the algorithm at time $n$ or when it returns FAIL, whichever happens first. Doing so, we are also able to bound the probability of FAIL. The expected total cost can be decomposed into two parts: the sum of differences of consecutive elements belonging to the same block and to different blocks. The first part is simple:

\begin{lemma}
The expected total cost due to pairs of elements from the same block is at most $3\T\pa{r(1+\delta)}$.
\end{lemma}
\begin{proof}
    Consider any block $C$. Its size is either $r(1+\delta)$ or $r\delta$. The block $C$ is the array of an instance of \texttt{Stochastic-Online-Sorting} with elements following the uniform distribution on $\spa*{\frac{i-1}m, \frac im}$ for some $i$. Thus, combining \Cref{lem:linear} and~\Cref{lem:shorter_sequence} (and using the assumption of monotonicity of $\T(\cdot)$) we can bound the expected cost inside $C$ by:
    \[\pa*{\frac im - \frac{i-1}m}\cdot \T\pa{\abs{C}} \leq \frac 1m \cdot \T\pa{r(1+\delta)}.\]
    Summing this over $3m$ blocks, we get the desired result.
\end{proof}

For the second part, we have to analyse the pairs of consecutive elements belonging to different blocks. Except for one pair, the two blocks are either both in $A$ or both in $B$. The remaining pair is between the last element of the $A$ part and the first in the $B$ part, and adds at most $1$ to the total cost.
 Let us now focus on the case of two $A$ blocks. If $A_i$, $A_j$ are two consecutive nonempty blocks ($i < j$), then the numbers in those blocks belong to $\spa*{\frac{i-1}m, \frac {i}m}$ and $\spa*{\frac{j-1}m, \frac{j}m}$. Thus, the difference between the last number in the block $A_i$ and the first in the block $A_j$ is at most $\frac{j}m - \frac{i-1}m \leq \frac{j-i+1}m$. We can observe that when summing this over all pairs of consecutive nonempty blocks, the expression telescopes (that is, all middle indices are taken once with $+$ sign and once with $-$ sign). If we let $1\leq \alpha_1 < \alpha_2 < \dots < \alpha_k \leq m$ be the indices of nonempty $A$ blocks, the sum of differences is bounded by:
\[
    \sum_{i=1}^{k-1}{\frac{\alpha_{i+1}-\alpha_i+1}m} = \frac{\alpha_k-\alpha_1+k-1}m \leq \frac{m-1+m-1}m < 2.
\]

It remains to analyse the difference between two consecutive elements belonging to different blocks in $B$. Fix any two consecutive nonempty blocks $B_i$, $B_j$ ($i < j$). Let $i' \leq i$ and $j' \leq j$ be such that the blocks $B_i, B_j$ contain elements overflowing $A_{i'}$ and $A_{j'}$, respectively. Then their elements belong to intervals $\spa*{\frac{i'-1}m, \frac {i'}m}$ and $\spa*{\frac{j'-1}m, \frac{j'}m}$, respectively. Thus, the difference between the last number in block $B_i$ and the first number in block $B_j$ is bounded by $\frac{\abs{i'-j'}+1}m$. We can bound it further using the triangle inequality:
\begin{align*}
\frac{\abs{i'-j'}+1}m = \frac{\abs{(i'-i) + (i - j) + (j-j')}+1}m &\leq \frac{\abs{i'-i} + \abs{i - j} + \abs{j-j'}+1}m \\
&= \frac{(i-i') + (j - i) + (j-j')+1}m.
\end{align*}
Define $1\leq \beta_1 < \beta_2 < \dots < \beta_\ell \leq 2m$ to be the indices of nonempty $B$ blocks. Let $\beta_i'$ be such that block $B_{\beta_i}$ contains numbers overflowing block $A_{\beta_i'}$. The sum of differences of consecutive elements in different blocks in $B$ is bounded by
\begin{align*}
    \sum_{i=1}^{\ell-1}{\frac{(\beta_{i}-\beta_{i}') + (\beta_{i+1}-\beta_i) + (\beta_{i+1}-\beta_{i+1}') +1}m}
    &= \frac{\beta_\ell'-2\beta_1+\beta_1'+\ell-1}m + 2\sum_{i=1}^{\ell}{\frac{\beta_{i}-\beta_{i}'}{m}} \\
    &\leq \frac{\beta_\ell'-\beta_1+\ell-1}m + 2\sum_{i=1}^{\ell}{\frac{\beta_{i}-\beta_{i}'}{m}}\\
    &\leq \frac{m-1+2m-1}m + 2\sum_{i=1}^{\ell}{\frac{\beta_{i}-\beta_{i}'}{m}} \\
    &< 3 + 2\sum_{i=1}^{\ell}{\frac{\beta_{i}-\beta_{i}'}{m}}.
\end{align*}
We obtain the following lemma:
\begin{lemma}
    The total cost due to pairs of elements from different blocks is at most
    \[6 + 2\sum_{i=1}^{\ell}{\frac{\beta_{i}-\beta_{i}'}{m}}\]
    \label{lem:total_cost}
\end{lemma}
\begin{proof}
    Every pair of elements contributing to this part of the cost is either in two different $A$ blocks (the total cost for such pairs is bounded by $2$), has one element in $A$ and one in $B$ (there is at most one such pair so it is bounded by $1$) or has two elements in different $B$ blocks (and this is the rest of the desired sum).
\end{proof}
Therefore, to analyse the complexity, we have to bound the last sum. For an index $1\leq j \leq m$, let $Y_j$ be the number of blocks from $B$ occupied by the elements overflowing block $A_j$. Let $Y_{j}=0$ for $j > m$. Denote by $\I$ the set of all pairs $(i, j)$, $i< j$, such that $Y_i+\dots+Y_{j-1} > j-i$. The following lemma assigns some elements of $\I$ to indices $\beta_i$ and allows us to express the sum completely without $\beta_i$.

\begin{lemma}
\[\E{\sum_{i=1}^{\ell}{\frac{\beta_{i}-\beta_{i}'}{m}}} \leq \sum_{1 \leq i < j \leq 2m}{\frac{j-i}{m}\cdot \Prob{(i, j) \in \I}}.\]
\label{lem:cost_of_I}
\end{lemma}
\begin{proof}

\begin{figure}[h]
\centering
\includegraphics[width=0.6\textwidth]{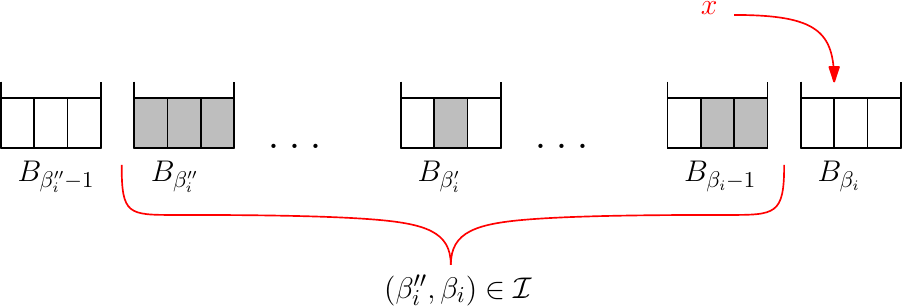}
\caption{Illustration of the proof of~\Cref{lem:cost_of_I}. During insertion of element $x$ to the block $B_{\beta_i}$, the previous empty block is $B_{\beta_i''-1}$.}
\end{figure}

Take $1 \leq i \leq \ell$ such that $\beta_i' < \beta_i$. Consider the moment when the algorithm inserts the first element to block $B_{\beta_i}$. Since the algorithm chose $\beta_i$ to be the smallest index of an empty block after block $B_{\beta_i'}$, the blocks $B_{\beta_i'}, \dots, B_{\beta_i-1}$ were nonempty. Denote by $\beta_i''\geq 1$ the smallest index such that the blocks $B_{\beta_i''}, \dots, B_{\beta_i-1}$ were nonempty. We have $\beta_i''\leq\beta_i'$. Observe that all these blocks contain elements from the range $\spa*{\frac{\beta_i''-1}m, \frac {\beta_i-1}m}$ because smaller elements would occupy the block $B_{\beta_i''-1}$ first (and it is empty) and larger elements cannot occupy blocks with such small indices. Thus, overflows of blocks $A_{\beta_i''}, \dots, A_{\beta_i-1}$ cause allocation of more than $\beta_i-\beta_i''$ blocks in $B$. This can be expressed using $Y_j$:
\[Y_{\beta_i''}+\dots+Y_{\beta_i-1} > \beta_i-\beta_i''.\]
We have $(\beta_i'', \beta_i) \in \I$ and the pairs $(\beta_i'', \beta_i)$ are pairwise distinct (because $\beta_i$ are pairwise distinct). Recall that $\beta_i''$ are only defined for $\beta_i\neq \beta_i'$. We can bound:

\[
\sum_{i=1}^{\ell}{\frac{\beta_{i}-\beta_{i}'}{m}}
= \sum_{i\in \spa \ell, \beta_i\neq\beta_i'}{\frac{\beta_{i}-\beta_{i}'}{m}} 
\leq \sum_{i\in \spa \ell, \beta_i\neq\beta_i'}{\frac{\beta_{i}-\beta_{i}''}{m}}
\leq \sum_{(i, j) \in \I}{\frac{j-i}{m}}.
\]
Therefore:
\[
\E{\sum_{i=1}^{\ell}{\frac{\beta_{i}-\beta_{i}'}{m}}}
\leq \E{\sum_{(i, j) \in \I}{\frac{j-i}{m}}}
\leq \sum_{1 \leq i < j \leq 2m}{\frac{j-i}{m}\cdot \Prob{(i, j) \in \I}}. \qedhere
\]
\end{proof}

We have to bound the probability that a pair belongs to $\I$.

\begin{lemma}
    \label{lem:expected_y}
    $\E{Y_j} \leq 2\exp\pa*{-\frac{r\delta^2}3}$ for $1 \leq j \leq m$.
\end{lemma}
\begin{proof}
    For a positive integer $x$, we can observe that $Y_j\geq x$ if and only if the total number of elements overflowing $A_j$ is at least $(x-1)\cdot \delta r+1$, which is equivalent to saying that the total number $Z_j$ of elements of $a$ which are in the range $\spa*{\frac{j-1}m, \frac jm}$ is at least $r(1+\delta) + (x-1)\cdot \delta r +1 = r(1+x\delta)+1$. This in turn can be bounded by Chernoff's bound: each of $n$ elements of $a$ belongs to this interval with probability $\frac1m$ (so the expected number of them is $r$). Formally
    \begin{align*}
        \Prob{Y_j \geq x} &= \Prob{Z_j > r(1+x\delta)} = \Prob{Z_j > \E{Z_j}(1+x\delta)} \leq \exp\pa*{-\frac{r\pa{x\delta}^2}{2+x\delta}} \\
        &\leq \exp\pa*{-rx\delta\cdot \frac{x\delta}{x\delta+2}} \leq \exp\pa*{-rx\delta\cdot \frac{\delta}{\delta+2}} \leq \exp\pa*{-rx\delta^2\cdot \frac{1}{3}}
    \end{align*}
    since $\delta = \frac{\eps}3 \leq \frac13$.
    We can use this quantity to estimate the expected value:
    \begin{align*}
        \E{Y_j} = \sum_{x=1}^{\infty}\Prob{Y_j \geq x} \leq \sum_{x=1}^{\infty} \exp\pa*{-\frac{r\delta^2}3\cdot x} \leq 2\exp\pa*{-\frac{r\delta^2}3}
    \end{align*}
    since the last sum is a geometric series with ratio $\exp\pa*{-\frac{r\delta^2}3}\leq \frac 12$.
\end{proof}

Observe that for $1 \leq i < j \leq 2m$ by the linearity of expectation we have
\[\E{Y_i+\dots+Y_{j-1}} \leq 2\pa{j-i}\exp\pa*{-\frac{r\delta^2}3}.\]
Thus, by Markov's inequality we get

\begin{corollary}
    $\Prob{(i, j) \in \I} \leq 2\exp\pa*{-\frac{r\delta^2}3}$.
    \label{lem:full_interval_short}
\end{corollary}

This is clearly not sufficient for our purposes (there are $\Theta\pa{m^2}$ intervals) but it is good enough for short intervals. For longer intervals we observe that the values $Y_j$ for different $j$ are not independent but there is an extremely low correlation between them. Thus, we need a concentration inequality more general than Chernoff's bound. We defer the proof of the following lemma to~\Cref{sec:full_interval_long_proof}.

\begin{lemma}
    $\Prob{(i, j) \in \I} \leq \exp\pa*{-\frac{j-i}{16r}}$.
    \label{lem:full_interval_long}
\end{lemma}

\noindent Observe that if $i > m$, then $(i, j) \not\in \I$ because all $Y_k$ for $k > m$ are $0$. Thus, we can calculate:

\begin{align}
    \sum_{1 \leq i < j \leq 2m}{\frac{j-i}{m}\cdot \Prob{(i, j) \in \I}} &\leq \sum_{i=1}^m\sum_{d=1}^{2m-i}{\frac dm\cdot \Prob{(i, i+d) \in \I}} \nonumber\\
    &\leq \sum_{d=1}^{2m}\frac{dm}m\cdot\min\pa*{\exp\pa*{-\frac d{16r}}, 2\exp\pa*{-\frac{r\delta^2}3}} \nonumber\\
    &\leq \sum_{d=1}^{2m} d\cdot\min\pa*{\exp\pa*{-\frac d{16r}}, 2\exp\pa*{-\frac{r\delta^2}3}}\label{eq:linear_probing}.
\end{align}

In~\Cref{sec:calculus} we show that the last sum can be bounded by $\Oh\pa{1}$.
We now have all the ingredients to prove the main theorem of this section.

\begin{theorem}
    The expected cost of the algorithm is bounded by $\Oh\pa{\T\pa{r(1+\delta)}} \leq \Oh\pa{\T\pa{\delta^{-4}}}$.
    \label{th:exp_cost}
\end{theorem}
\begin{proof}
    There are two cases, either the algorithm returns FAIL or not. If it does not, we can bound its cost by~\Cref{lem:total_cost,lem:cost_of_I} together with~\Cref{eq:linear_probing} to bound the complexity by $3\T\pa{r(1+\delta)} + \Oh\pa{1} = \Oh\pa{\T\pa{r(1+\delta)}}$. It remains to bound the probability of returning FAIL. Observe that when the algorithm returns FAIL, the blocks $B_{m}, \dots, B_{2m}$ are nonempty (otherwise, the algorithm could allocate one of them). Thus, $Y_1 + \dots + Y_m > m$ and $(1, m+1) \in \I$. We claim that the probability of this event is at most $\Oh\pa{\frac 1n}$. This is sufficient to conclude that the algorithm has the required complexity: the cost is always bounded by $n$ so the case of FAIL does not impact the complexity.
    
    It remains to prove the following claim: $\Prob{(1, m+1) \in \I} \leq \frac Cn$ for some constant $C$ independent of $n$ and $\delta$. Similarly to~\Cref{eq:linear_probing} the cases of small and large $n$ have to be treated differently. Observe that~\Cref{lem:full_interval_short} gives the claim for $n \leq \frac{C}{2\exp\pa*{-\frac{r\delta^2}3}} = \frac{C}2\cdot \exp\pa*{\frac 1{3\delta}}$. In turn, \Cref{lem:full_interval_long} gives the bound
    \[
    \exp\pa*{-\frac m{16r}} = \exp\pa*{-\frac n{16r^2}} \leq \pa*{\frac {16r^2}n}^2 \leq \frac Cn \hspace{0.5cm} \text{for } n \geq \frac{256r^4}C = \frac{256}{C\delta^{12}}
    \]
    where we use inequality $e^x \geq x^2$ holding for $x \geq 0$. It suffices to choose the constant $C$ such that these two cases cover the whole range of $n$'s, that is:
    \[\frac{256}{C\delta^{12}} \leq \frac{C}2\cdot \exp\pa*{\frac 1{3\delta}} \iff C^2 \geq \frac{512}{\delta^{12}\exp\pa{\frac 1{3\delta}}}\]
    holds for all $\delta > 0$.
    Such $C$ clearly exists since by Taylor's expansion $\exp\pa{\frac 1{3\delta}} \geq \frac{1}{12!\cdot \pa{3\delta}^{12}}$ and we can take $C \geq \sqrt{512\cdot 12! \cdot 3^{12}}$.
\end{proof}

\subsection{High probability results}

Observe that if $n = \poly\pa{\frac1\delta}$ and the procedure \texttt{Stochastic-Online-Sorting} works with high probability, then we can simply not use the additional space and run the algorithm with $\epsilon=0$. Our aim is to show that for larger values of $n$, our algorithm works with high probability.

First, we show that with high probability the algorithm does not return FAIL. In the previous section we already had a result of this type but now we also assume $n \geq \poly\pa{\frac1\delta}$. High probability is sufficient to henceforth assume that the algorithm does not return FAIL.

\begin{lemma}
    \label{lem:fail}
    Assume $n \geq \delta^{-7}$. With high probability the algorithm does not return FAIL.
\end{lemma}
\begin{proof}
    Similarly to the proof of~\Cref{th:exp_cost}, it suffices to prove that for any constant $c > 0$, it holds that
    \[\Prob{(1, m+1) \in \I} \leq \Oh\pa{n^{-c}}.\]
    By~\Cref{lem:full_interval_long} we have
    \[\Prob{(1, m+1) \in \I} \leq \exp\pa*{-\frac{m}{16r}} = \exp\pa*{-\frac{1}{16}n\delta^{6}}.\]
    Take $n \geq \delta^{-7}$. For $c \in \Z$, by the Taylor's series:
    \[\exp\pa*{\frac{1}{16}n\delta^{6}} \geq \exp\pa*{\frac{1}{16}n^{\frac 17}} \geq \frac{n^c}{16^{7c}\pa{7c}!} = \Omega\pa{n^c}.\]
    The two chains of inequalities above yield the required result for $c \in \Z$. For $c \not \in \Z$, it suffices to consider $\ceil{c}$.
\end{proof}

The cost of our algorithm is bounded by the sum of a constant and:
\begin{itemize}
    \item the sum of the costs of the $3m$ instances of \texttt{Stochastic-Online-Sorting}, each of size at most $r(1+\delta)$. Denote the sum by $S$.
    \item the expression from~\Cref{lem:cost_of_I} which we split into two parts:
        \[\sum_{1 \leq i < j \leq 2m}{\frac{j-i}{m}\cdot \spa{(i, j) \in \I}} = \sum_{\substack{1 \leq i < j \leq 2m \\ j-i < \Delta}}{\frac{j-i}{m}\cdot \spa{(i, j) \in \I}} + \sum_{\substack{1 \leq i < j \leq 2m \\ j-i \geq \Delta}}{\frac{j-i}{m}\cdot \spa{(i, j) \in \I}}\]
        for a suitably chosen value of $\Delta \geq 8r$ which we decide later. Denote the two sums by $I_1$ and $I_2$.
\end{itemize}
In the lemmas leading to \Cref{th:exp_cost} we prove that $\E{S} = \Oh\pa{\T\pa{r(1+\delta)}}$ and $\E{I_1}, \E{I_2} = \Oh\pa{1}$. We want to establish bounds on the tail probabilities of $S, I_1, I_2$.

The tail probability of $S$ can be bounded using Hoeffding's inequality by observing that each instance has cost in the interval $[0, \frac{r(1+\delta)}m]$. The costs of different instances are not independent because the number of elements falling into blocks can be different but we can use~\Cref{lem:shorter_sequence} to first bound the cost of each instance by the expected cost of a full block and then use a coupling argument:
\[\Prob{S > \E{S}+t} \leq \exp\pa*{-\frac{2t^2}{3m\cdot\pa{\frac{r(1+\delta)}m}^2}} = \exp\pa*{-\frac{2nt^2}{3r^3\pa{1+\delta}^2}} \leq \exp\pa*{-\frac{nt^2}{r^4}} = \exp\pa*{-nt^2\delta^{12}}.\]
Thus, if $n = \Omega\pa{\delta^{-13}}$, then taking $t = \Oh\pa{1}$, we deduce that $S \leq \E{S}+\Oh\pa{1}$ with high probability.

The following lemma uses a nonstandard concentration inequality and is proved in~\Cref{sec:I_tail_proof}. 

\begin{lemma}
    If $\Delta \geq 8r$, then $\Prob{I_1 > s} \leq \exp\pa*{-\frac{n}{\Delta^7} \cdot s}$ for any $s \geq 2\E{I_1} = \Oh\pa{1}$.
    \label{lem:I_tail}
\end{lemma}

We can also bound $I_2$. By~\Cref{lem:full_interval_long}
\[\Prob{I_2>0} \leq \sum_{\substack{1 \leq i < j \leq 2m \\ j-i \geq \Delta}}{\Prob{(i, j) \in \I}} \leq 2m^2\cdot \exp\pa*{-\frac{\Delta}{16r}}.\]

By taking $\Delta = \Omega\pa{r\log n}$ and assuming $n = \Omega\pa{\delta^{-22}}$, we can deduce that $I_1, I_2$ are constant with high probability.
As mentioned earlier, for $n = \poly\pa{\frac1\delta}$, we can run the algorithm for $\epsilon=0$ on the whole array.
Together, this proves the following result:

\main*

\subsection{Self-bounded functions}

We use a nonstandard concentration inequality. It concerns the values of so-called self-bounded functions. The first concentration inequality on the value of a self-bounded function was introduced by \cite{DBLP:journals/rsa/BoucheronLM00}. The following description follows~\cite[Section 14.6]{DBLP:books/daglib/0025902}. One could also refer to \cite[Theorem 6.21]{DBLP:books/daglib/0035704} which is a slightly stronger version of the inequality.

Let $f : [m]^n \to \R_{\geq 0}$. For $\bar{x} \in [m]^n$ and $p \in [n]$ define $f_p(\bar{x}) = \min{f(\bar x')}$ where the minimum is taken over all $\bar x'$ which have all coordinates the same as $\bar{x}$, except possibly on the $p$-th coordinate. It is easy to see that $f_p \leq f$. For $\lambda \in \R_{\geq 0}$ we say $f$ is \emph{$\lambda$-self-bounded} if for any $\bar{x} \in [m]^n$
\[0 \leq f(\bar{x})-f_p(\bar{x}) \leq 1\]
for any $p \in \spa n$ and
\[\sum_{p \in [n]}\pa{f(\bar{x})-f_p(\bar{x})} \leq \lambda f(\bar{x}).\]

\begin{lemma}[14.6, \cite{DBLP:books/daglib/0025902}]\label{lem:self_bounded}
    Let $\pa{X_i}_{i=1}^n$ be independent random variables taking values in $[m]$ and $f$ be $\lambda$-self-bounded. Then the random variable $X = f(X_1, \dots, X_n)$ satisfies:
    \[\Prob{X > \E{X} + t} \leq \exp\pa*{-\frac{t^2}{2\lambda\pa{\E{X}+t}}}.\]
\end{lemma}

\noindent In particular, if $s \geq 2\E{X}$ we can bound
\[\Prob{X > s} \leq \exp\pa*{-\frac{\pa{s-\E{X}}^2}{2\lambda s}} \leq \exp\pa*{-\frac{s^2}{8\lambda s}} = \exp\pa*{-\frac{s}{8\lambda}}.\]

\subsubsection{Proof \texorpdfstring{of~\Cref{lem:full_interval_long}}{of Lemma \getrefnumber{lem:full_interval_long}}}
\label{sec:full_interval_long_proof}

In our case, the inequality can be used as follows. For $1 \leq i < j \leq 2m$, we want to estimate the tail probability of the random variable $Y_i + \dots + Y_{j-1}$. Let $X_i$ be such that $a_i \in [\frac{X_i-1}m, \frac{X_i}m]$ (that is, the index of the block $A$ to which we try to insert the element $a_i$). Then define $f$ to be the function such that $f(X_1, \dots, X_n) = Y_i + \dots + Y_{j-1}$. Formally, for a given $\bar{x} \in [m]^n$ let $z_k$ be the number of indices $p$ such that $x_p=k$. To calculate the respective value of $y_k$, note that the first $r\pa{1+\delta}$ of the $z_k$ elements fall into block $A_k$, the next element allocates a new $B$ block and then subsequent $B$ blocks are allocated every $r\delta$ elements. Thus, we can write an explicit formula for the number of occupied $B$ blocks:
\[y_k = \ceil*{\max\pa{0, z_k-r(1+\delta)}\cdot \frac1{r\delta}}\]
and define $f$ as
\[f(\bar{x}) = \sum_{i \leq k < j}{y_k}.\]
From the definition, it is clear that for $\bar x = (X_1, \dots, X_n)$ it holds that $y_k = Y_k$.

\begin{lemma}
    The function $f$ is $2r$-self-bounded.
\end{lemma}
\begin{proof}
    Fix $\bar{x} \in [m]^n$. For any $p \in [n]$, changing the value of $x_p$ can decrease the value of $z_{x_p}$ by at most one (without decreasing other $z$'s). Thus, the value of $y_{x_p}$ can decrease by at most $1$. Hence, $f_p(\bar{x}) \geq f(\bar{x})-1$ and if the equality occurs, $i \leq x_p < j$ and $y_{x_p} > 0$. Thus
    \[
    \sum_{p \in [n]} \pa{f(\bar{x}) - f_p(\bar{x})}
    \leq \sum_{i \leq k < j, y_k > 0}{z_k} 
    \overset{{\color{red}(\ast)}}{\leq}  2r\sum_{i \leq k < j}{y_k}
     = 2rf\pa{\bar{x}}\]
    where the inequality~{\color{red}($\ast$)} remains to be proved. It suffices to show that $z_k \leq 2ry_k$ for any $i \leq k < j$ such that $y_k > 0$. From the definition we have $y_k \geq \max\pa{0, z_k-r(1+\delta)}\cdot \frac1{r\delta} \geq \pa{z_k-r(1+\delta)}\cdot \frac1{r\delta}$ so $z_k \leq y_k\cdot r\delta+r(1+\delta)$. This is less than $2ry_k$ for $y_k$ positive.
\end{proof}

This is all we need to prove~\Cref{lem:full_interval_long}. Since $\E{Y_i + \dots + Y_{j-1}} \leq 2\pa{j-i}\exp\pa*{-\frac{r\delta^2}3} < \frac{j-i}2$ we can bound using~\Cref{lem:self_bounded}:
\[
    \Prob{Y_i + \dots + Y_{j-1} > j-i} \leq \exp\pa*{-\frac{j-i}{16r}}
\]
which proves~\Cref{lem:full_interval_long}.

\subsubsection{Proof \texorpdfstring{of~\Cref{lem:I_tail}}{of Lemma \getrefnumber{lem:I_tail}}}
\label{sec:I_tail_proof}

Similarly to the proof of~\Cref{lem:full_interval_long}, we consider a function $g$, such that $g(X_1, \dots, X_n) = \frac{m}{\Delta^3}\cdot I_1$ and for any $\bar{x}$ we define $y_k, z_k$ analogously. The value of $g$ is given by:

\begin{align*}
g(\bar{x}) &= \frac{m}{\Delta^3}\sum_{\substack{1 \leq i < j \leq 2m \\ j-i < \Delta}}{\frac{j-i}{m}\cdot \spa{y_i+\dots+y_{j-1} >j-i}}\\
&= \frac{1}{\Delta^3}\sum_{\substack{1 \leq i < j \leq 2m \\ j-i < \Delta}}{\pa{j-i}\cdot \spa{y_i+\dots+y_{j-1} >j-i}}.
\end{align*}

\begin{lemma}
    If $\Delta \geq 8r$, the function $g$ is $\Delta^3$-self-bounded.
\end{lemma}
\begin{proof}
    Fix $\bar{x} \in [m]^n$. First, we have to check that $g\pa{\bar x} -g_p\pa{\bar x} \leq 1$. This follows from observing that changing the value of $x_p$ may decrease the value of $y_{x_p}$ by at most one and thus, at most $\Delta^2$ pairs $(i, j)$ leave $\I$ after the change. Each pair has difference at most $\Delta$, hence the sum decreases by at most $\frac{1}{\Delta^3}\Delta^2\Delta = 1$.
    Now, we have to prove the bound
    \[
        \sum_{p \in [n]} \pa{g(\bar{x}) - g_p(\bar{x})} \leq \Delta^3 \cdot g(\bar{x}).
    \]
    Since $g$ is given by a linear combination of $\spa{y_i+\dots+y_{j-1} > j-i}$, it suffices to prove that for any pair $(i, j)$ with $j-i < \Delta$ it holds that
    \[
        \sum_{p \in [n]} \pa*{\spa{y_i+\dots+y_{j-1} >j-i} - \spa{y_i+\dots+y_{j-1} >j-i}_p} \leq \Delta^3 \cdot \spa{y_i+\dots+y_{j-1} >j-i}.
    \]
    For each $p \in \spa n$ it holds that $0 \leq \spa{y_i+\dots+y_{j-1} >j-i} - \spa{y_i+\dots+y_{j-1} >j-i}_p \leq 1$. Thus, our aim is to bound  (by $\Delta^3$) the number of indices such that this quantity is $1$. If $y_i+\dots+y_{j-1} \neq j - i + 1$, there is nothing to prove because changing the value of $x_p$ can decrease at most one value of $y_k$, namely $y_{x_p}$. Hence, we assume that $y_i+\dots+y_{j-1} = j-i+1$ and consider only indices $p$ such that $i \leq x_p < j$ (there are $z_i+\dots + z_{j-1}$ of them). We can estimate:
    \[
        z_i+\dots + z_{j-1} \leq \pa{j-i}\cdot r\cdot(1+\delta + \delta\Delta) < 2r\delta\Delta^2 < \Delta^3 
    \] 
    because for $i \leq k < j$ it holds that $y_k \leq j-i+1$ so $z_k \leq r\pa{1+\delta}+\pa{j-i+1}r\delta \leq r\cdot(1+\delta + \delta\Delta)$.
\end{proof}

Thus, by~\Cref{lem:self_bounded} we can deduce that for any $s\geq2\E{I_1} = \Oh\pa{1}$ and $\Delta \geq 8r$ it holds that
\[
    \Prob{I_1 > s} = \Prob{\frac{m}{\Delta^3}\cdot I_1 > \frac{m}{\Delta^3} \cdot s} \leq \exp\pa*{-\frac{m}{\Delta^3} \cdot \frac{s}{8\Delta^3}} \leq \exp\pa*{-\frac{n}{\Delta^7} \cdot s}
\]
which proves~\Cref{lem:I_tail}.

\section{Lower bound}

We present a lower bound for \emph{stochastic online sorting on larger arrays}. The analysis uses ideas similar to the lower bound for \emph{stochastic online sorting} presented by Hu \cite{DBLP:conf/soda/000126b}. Our proof generalises Hu's result and involves simpler computations.

As in Hu's proof, we want to allow randomised algorithms. As any randomised algorithm is a distribution over deterministic algorithms,
its expected cost is the weighted average of expected costs of deterministic algorithms. Thus, if we are able to prove that,
for any fixed deterministic algorithm $\A$ allocating $n$ independent random uniform $[0, 1]$ numbers on an array of size $n+x$,
the expected cost of $\A$ is $\Omega\pa{\log{\frac{n}{x+1}}}$, we will be able to conclude that the same lower bound holds for any
randomised algorithm.

For the lower bound, we will only analyse a part of the cost caused by differences between elements that do not have empty cells between them. We can think of $\A$ as a function assigning elements of the sequence $a$ to the cells of the array. We say an element $a_i$ is
\begin{description}
    \item[neighbouring] if it is placed in a cell next to some previously inserted element $a_j$,
    \item[far] if for any previously inserted element $a_j$ which has an empty cell next to it, it holds that $\abs{a_i-a_j} \geq \frac{1}{24\pa{n-i+1+x}}$.
\end{description}

Observe that when an element $a_i$ is inserted, there are $n-i+1+x$ free cells. Thus, there are at most $2\pa{n-i+1+x}$ elements which neighbour an empty cell at that moment. The total length of intervals of radius $\frac{1}{24\pa{n-i+1+x}}$ centred at such elements is at most $\frac 16$. Thus, the probability that $a_i$ is far is at least $\frac56$.

Each pair of elements in adjacent cells contributes to the cost. If an inserted element is both far and neighbouring, it creates a pair with significant contribution. We use such elements to bound the cost.

\begin{lemma}
    For any $4\pa{x+1} \leq y \leq \frac n3$, among the $2y$ elements $a_{n-3y+1}, a_{n-3y+2}, \dots, a_{n-y}$, the expected number of elements which are simultaneously neighbouring and far is at least $\frac y{24}$.
\end{lemma}
\begin{proof}
    Consider the moment after inserting the first $n-3y$ elements. There are $3y+x$ free array cells and at most $3y+x-1$ pairs of consecutive empty cells. Each time a non-neighbouring element is inserted, the number of pairs of consecutive empty cells drops by $2$, except for the at most $2$ elements inserted at the boundaries. Thus, all but at most $\frac{3y+x+1}2$ of the last $3y$ elements are neighbouring. Denoting by $F$ the number of far elements among $a_{n-3y+1}, a_{n-3y+2}, \dots, a_{n-y}$, it can be seen that there are at least $F-\frac{3y+x+1}2$ elements among them which are simultaneously neighbouring and far. The expected value of this quantity is:
    \[\E{F-\frac{3y+x+1}2} = \E{F}-\frac{3y+x+1}2 \geq \frac53y - \frac{3y+x+1}2 = \frac{y-3x-3}6 \geq \frac y{24}\]
    because each of the $2y$ elements is far with probability $\geq \frac 56$.
\end{proof}
During the insertion of the elements $a_{n-3y+1}, a_{n-3y+2}, \dots, a_{n-y}$ some pairs of neighbouring cells become full.
Each such pair contributes to the cost. We can lower bound their total contribution as follows.
Inserting an element that is both neighbouring and far adds at least $\frac{1}{24\pa{n-i+1+x}} \geq \frac{1}{24\pa{3y+x}} \geq \frac{1}{80y}$
to the total cost. Thus, elements $a_{n-3y+1}, a_{n-3y+2}, \dots, a_{n-y}$ contribute in expectation at least
$\frac y{24} \cdot \frac{1}{80y} \geq \frac{1}{2000}$ in total.

Now, we apply the above reasoning for $y=4\pa{x+1}, 12\pa{x+1}, \dots, 4\cdot 3^i\pa{x+1}, \dots$,
adding their expected contribution to the total cost to obtain a lower bound
of $\frac{1}{2000}\cdot\log_{3}{\frac{n}{12\pa{x+1}}}$, which for $x\leq n/24$ is $\Omega\pa{\log{\frac{n}{x+1}}}$.
For $x > n/24$, we observe that after inserting the first two elements the expected cost is $1/3$, and then it cannot
decrease after inserting the subsequent elements by the triangle inequality.
Substituting $x=\epsilon n$, we get the following result:

\mainlower*

\noindent Additionally, for $x=0$ we recover Hu's result \cite{DBLP:conf/soda/000126b}.
\begin{theorem}
    The expected cost of any algorithm for \emph{stochastic online sorting} is $\Omega\pa{\log n}$.
\end{theorem}

\section{Calculus \texorpdfstring{from~\Cref{sec:main}}{from Section \getrefnumber{sec:main}}}
\label{sec:calculus}

We have to prove that the quantity
    \[\sum_{d=1}^{2m} d\cdot\min\pa*{\exp\pa*{-\frac d{16r}}, 2\exp\pa*{-\frac{r\delta^2}3}}\]
is bounded and the bound is independent of $\delta$. Recall that $r = \delta^{-3}$.

\begin{lemma}
    For $x \geq 64r$,
    \[\sum_{d=x}^{2m} d\cdot\exp\pa*{-\frac d{16r}} \leq 64xr\cdot\exp\pa*{-\frac x{16r}}.\]
\end{lemma}
\begin{proof}
    Let $\alpha_d = d\cdot\exp\pa*{-\frac d{16r}}$. Observe that for $d \geq x$ (using the inequality $\exp\pa{-y} \leq 1-\frac y2$ for $y \in [0, 1]$)
    \begin{align*}
        \frac{\alpha_{d+1}}{\alpha_d} = \frac{d+1}d\exp\pa*{-\frac 1{16r}} \leq \frac{x+1}x\exp\pa*{-\frac 1{16r}} \leq \pa*{1+\frac{1}{64r}}\pa*{1-\frac 1{32r}} \leq 1-\frac 1{64r}
    \end{align*}
    Thus, $\alpha_d \leq \alpha_x\cdot\pa*{1-\frac1{64r}}^{d-x}$ and we can bound the sum using a geometric series:
    \begin{align*}
        \sum_{d=x}^{2m} \alpha_d \leq \sum_{d=x}^\infty \alpha_d \leq \alpha_x\sum_{d=x}^\infty{\pa*{1-\frac1{64r}}^{d-x}} = \alpha_x\cdot\frac{1}{1-\pa*{1-\frac1{64r}}} = 64r\alpha_x.
    \end{align*}
\end{proof}

Using the lemma for $x = 64r^2$ we can split the sum into two sums: for $d < 64r^2$ and for $d \geq 64r^2$. We can bound:
\begin{align*}
    \sum_{d=1}^{2m} d\cdot\min\pa*{\exp\pa*{-\frac d{16r}}, 2\exp\pa*{-\frac{r\delta^2}3}}
    &\leq 2x^2\exp\pa*{-\frac{r\delta^2}3}+64xr\cdot\exp\pa*{-\frac x{16r}}\\
    &=2\cdot\pa*{64r^2}^2\exp\pa*{-\frac{r\delta^2}3}+64r\cdot 64r^2\cdot\exp\pa*{-4r} \\
    &\leq\Oh\pa*{\delta^{-12}\exp\pa*{-\frac{\delta^{-1}}3}+\delta^{-9}\cdot\exp\pa*{-4\delta^{-3}}}
\end{align*}

This clearly tends to $0$ as $\delta \to 0$ so this is bounded in the neighbourhood of $0$. Since $0 < \delta = \frac{\eps}3 \leq 1$ and the function is continuous, we deduce that the last expression is $\Oh\pa{1}$.

\bibliographystyle{plain}
\bibliography{biblio}

\end{document}